\documentclass[sigconf]{acmart}
\usepackage{booktabs,tabularx,array,graphicx,xcolor,microtype}
\usepackage{amsmath}
\usepackage{placeins}

\copyrightyear{2027}
\acmYear{2027}
\setcopyright{cc}
\setcctype{by}
\acmConference[IUI Companion ’27]{Companion Proceedings of the 32nd International Conference on Intelligent User Interfaces}{February 08--11, 2027}{Helsinki, Finland}
\acmBooktitle{Companion Proceedings of the 32nd International Conference on Intelligent User Interfaces (IUI Companion ’27), February 08--11, 2027, Helsinki, Finland}
\acmDOI{10.1145/3817121.3874896}
\acmISBN{979-8-4007-2764-1/2027/02}

\newcommand{\startappendix}{\appendix
  \setcounter{table}{0}\renewcommand{\thetable}{S\arabic{table}}\renewcommand{\theHtable}{S\arabic{table}}
  \setcounter{figure}{0}\renewcommand{\thefigure}{S\arabic{figure}}\renewcommand{\theHfigure}{S\arabic{figure}}}

\makeatletter
\patchcmd{\@mkbibcitation}{\@article@string\unskip, \ref{TotPages}~\@pages@word.}{\@article@string\unskip, 5~pages.}{}{\ClassError{arxiv}{page-count patch failed}{}}
\makeatother

\newcommand{\arxivnote}{\begingroup\renewcommand{\thefootnote}{}%
  \footnotetext{This is the authors' extended version, with Appendices~\ref{app:relatedwork}--\ref{app:discussion} (the paper's supplementary material). The definitive Version of Record appears in \emph{IUI Companion~'27}, \url{https://doi.org/10.1145/3817121.3874896}.}%
  \endgroup}

\begin{document}

\title[Repair Opportunities in KSL]{Finding Errors Is Not Enough: Auditing Repair Opportunities in Continuous Korean Sign Language Interfaces}

\author{Junghyun Lee}
\orcid{0009-0008-3225-1345}
\email{ejunghyun@ewha.ac.kr}
\affiliation{\department{Department of Artificial Intelligence}\institution{Ewha Womans University}\city{Seoul}\country{Republic of Korea}}
\author{Hwiseo Kim}
\authornote{Both authors contributed equally to this research.}
\orcid{0009-0003-8793-6089}
\email{hwiai23@ewha.ac.kr}
\affiliation{\department{Department of Artificial Intelligence}\institution{Ewha Womans University}\city{Seoul}\country{Republic of Korea}}
\author{Yeonhee Kim}
\authornotemark[1]
\orcid{0009-0004-8073-4377}
\email{dusgml021128@gmail.com}
\affiliation{\department{Department of Artificial Intelligence}\institution{Ewha Womans University}\city{Seoul}\country{Republic of Korea}}
\author{Minjeong Kim}
\orcid{0009-0009-5576-575X}
\email{laputais@ewha.ac.kr}
\affiliation{\department{Department of Artificial Intelligence}\institution{Ewha Womans University}\city{Seoul}\country{Republic of Korea}}
\author{Junhyug Noh}
\correspondingauthor
\orcid{0000-0003-1239-8178}
\email{junhyug@ewha.ac.kr}
\affiliation{\department{Department of Artificial Intelligence}\institution{Ewha Womans University}\city{Seoul}\country{Republic of Korea}}

\renewcommand{\shortauthors}{Lee et al.}

\begin{abstract}
Confidence-based clarification can identify uncertain sign-language predictions, but a selected error may still be impossible to correct through the interface. We retrospectively audit these \emph{repair opportunities} in Conversational Repair Loop (CRL), a prototype for reviewing continuous Korean Sign Language (KSL) recognition. On 56 clips, confidence-based selection captures 23.0\% of erroneous predictions under a two-question-per-clip cap, close to a proposal-constrained error-selection oracle (23.7\%). Yet only 34/140 wrong-gloss predictions contain their reference label among five displayed candidates, and 37/87 missed signs lack any overlapping predicted segment. Under idealized user responses, confidence-selected corrections improve gloss F1 from 22.5 to 24.9 with candidate selection alone, versus 32.2 when typed labels are allowed. A hand-aware analysis also reveals that the single-stream evaluation target excludes annotations overlapping many apparent insertion errors and simultaneous non-dominant-hand signs. These results motivate evaluating clarification through question budgets, temporal coverage, available actions, and annotation scope, rather than error selection alone. No human correction or communication benefit is claimed.
\end{abstract}



\maketitle
\arxivnote

\begin{figure*}[tbp]
\centering
\includegraphics[width=\textwidth]{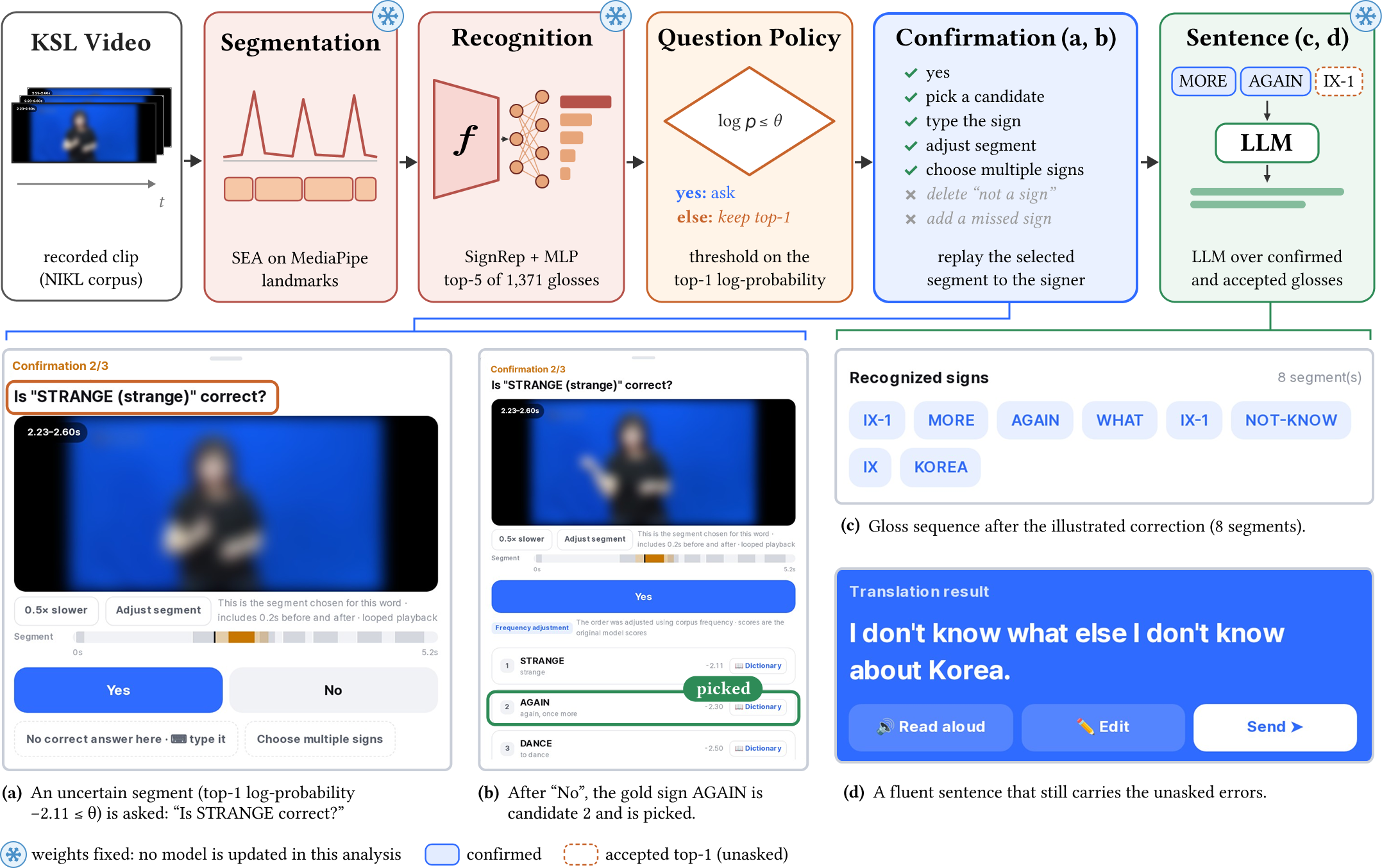}
\caption{\textbf{CRL pipeline and prototype.} Users can inspect the video and correct gloss predictions before sentence generation. The panels depict actual prototype interactions. Grey actions are not implemented. The counter in the screenshot includes two hand-tracking prompts outside the evaluated question policies. Blurred video frames \textcopyright{} National Institute of Korean Language (NIKL), used with permission and excluded from the article's CC BY license.}
\Description{CRL segments a recorded Korean Sign Language video, recognizes glosses, and asks the signer to review selected segments before sentence generation. Actual prototype screens show the signer rejecting STRANGE and choosing the second candidate, AGAIN. Five of eight segments remain unqueried, and errors persist in the generated sentence. All video regions are blurred for privacy.}
\label{fig:crl}
\end{figure*}

\section{Introduction}
\label{sec:intro}
Continuous sign-language recognition produces wrong glosses, fragmented intervals, and missed signs. These errors may be obscured by fluent downstream translation~\cite{camgoz2020transformers,hamidullah2026grounding}. A natural response is to show the underlying glosses and ask signers to inspect low-confidence segments, rather than reviewing every prediction~\cite{hendrycks2017baseline,amershi2019guidelines}. However, \emph{finding an error does not ensure that it can be repaired}. A question budget may leave errors unasked; a missing segment cannot be queried; a correct gloss may be absent from the offered candidates; and some errors require deleting, merging, or inserting segments rather than relabeling them.

These constraints are especially relevant to continuous Korean Sign Language (KSL), whose corpus annotates simultaneous activity on two hands even when an evaluation pipeline uses only one gloss stream. We study them using \emph{Conversational Repair Loop} (CRL), a prototype for local review and correction of predicted glosses. Rather than proposing a new recognizer or claiming improved accessibility, we conduct a retrospective \emph{repair-opportunity audit}. Our contributions are: (1) a budget-matched analysis of error selection; (2) an error-to-action audit and an idealized correction simulation isolating the effects of candidate lists and typed input; and (3) an analysis of how hand-specific annotations excluded from the evaluation target affect apparent errors and candidate availability. Together, these findings distinguish \emph{asking about an error} from \emph{providing a route to correct it}.
Analysis reports and a recorded walkthrough of CRL are available on our \href{https://junghyun-dia.github.io/ksl-repair-audit/}{project page}.

\section{System and Evaluation}
\label{sec:method}

\noindent\textbf{Prototype.} CRL segments prerecorded KSL video using SEA and MediaPipe landmarks~\cite{jiang2026sea,lugaresi2019mediapipe}; an MLP classifies pooled SignRep features~\cite{wong2025signrep} into a 1,371-gloss vocabulary. It displays five frequency-reranked candidates per predicted interval. Users can replay a queried segment, confirm or change its gloss, type another label, choose multiple signs, and adjust interval boundaries, after which the edited span is re-recognized; the resulting gloss sequence is sent to an LLM for sentence generation (Figure~\ref{fig:crl}). Manually entered glosses, including labels outside the recognition vocabulary, can be passed to the sentence-generation stage. Explicit deletion, merging, and creation of missing segments are not implemented. The deployed prototype uses a confidence threshold of $-1.81$, chosen on development clips, to trigger gloss-confirmation prompts.

\begin{figure*}[tbp]
\centering
\includegraphics[width=\textwidth]{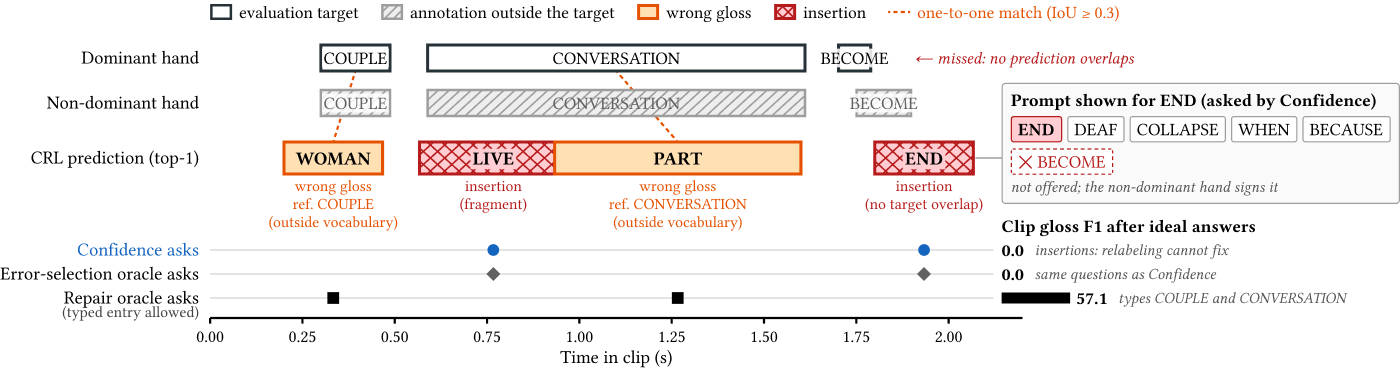}
\caption{\textbf{One test clip (2.2\,s) traced through the audit.} \emph{WOMAN} and \emph{PART} are wrong glosses whose references lie outside the vocabulary; \emph{LIVE} fragments \emph{CONVERSATION}; \emph{END} lies on the non-dominant-hand \emph{BECOME}, which its candidates omit; the dominant-hand \emph{BECOME} is missed. Confidence and the error-selection oracle (ties broken by confidence) ask the same two insertions, and relabeling fixes neither; the repair oracle with typed entry asks the two wrong-gloss predictions. The deployed threshold ($-1.81$) asks nothing. Glosses are English translations.}
\Description{Timeline of a 2.2-second test clip in six rows. The dominant-hand row shows the three evaluation-target glosses COUPLE, CONVERSATION, and BECOME; the non-dominant-hand row shows the same three glosses as annotation outside the evaluation target. The prediction row shows WOMAN and PART as wrong glosses matched to COUPLE and CONVERSATION, both outside the vocabulary; LIVE as an insertion that fragments CONVERSATION; and END as an insertion that lies on the non-dominant-hand BECOME. The dominant-hand BECOME is marked as missed because no prediction overlaps it. Marker rows show that Confidence and the error-selection oracle both ask LIVE and END, whereas the repair oracle with typed entry asks WOMAN and PART. A side panel lists the candidates shown for END (END, DEAF, COLLAPSE, WHEN, BECAUSE; BECOME is not offered) and the clip gloss F1 after ideal answers: 0.0 with no questions, 0.0 with Confidence, and 57.1 with the repair oracle when typed entry is allowed.}
\label{fig:timeline}
\end{figure*}

\smallskip
\noindent\textbf{Data and metrics.} We use the NIKL KSL Corpus~\cite{nikl2024ksl}. All model weights we trained used only 13 of its 15 sessions. The two remaining sessions supply 94 development clips, used earlier to choose decoding settings and question thresholds, and the 56 sentence-disjoint test clips analyzed here (301 target glosses). Target glosses comprise dominant-hand lexical signs and non-dominant-hand lexical signs without overlapping dominant-hand annotation. We match predicted and reference intervals one-to-one at temporal IoU $\geq0.3$, taking pairs in descending IoU: incorrect matched labels are \emph{wrong-gloss}, unmatched predictions are \emph{insertions}, and unmatched references are \emph{misses}. Gloss F1 is $2C/(N_{\mathrm{pred}}+N_{\mathrm{gold}})$, pooled over clips, where $C$ counts correctly labeled matches. Intervals \emph{overlap} when they share any time; overlap without a match serves only to subtype insertions and misses (Table~\ref{tab:repair}). These are evaluation categories, not verified linguistic causes. All measures concern gloss sequences; the LLM's sentences are not scored. The test clips had been inspected in earlier reports, and the frequency-prior weight had been tuned on held-out sentences that may include them, so this is a retrospective audit rather than an untouched holdout; person-level signer independence is also unverified, because two training sessions may include the same people under different signer IDs. This audit involved no newly recruited participants. See Appendices~\ref{app:data}--\ref{app:results} for setup details and further analyses.

\smallskip
\noindent\textbf{Selection and repair simulation.} Because a threshold asks different numbers of questions in different clips (0.77 per test clip on average), the offline comparison replaces it with a per-clip cap. Random and uncertainty-based policies rank intervals within each completed clip and select up to $k$. Confidence ranks intervals by the recognizer log-probability of the \emph{displayed} top-1 gloss (before frequency-prior adjustment); Random averages 1,000 draws per clip. Predicted-segment error capture is the fraction of erroneous predictions queried, excluding gold misses. We compare Confidence with an \emph{error-selection oracle} that asks erroneous proposals first, whether wrong-gloss or insertion, breaking ties by confidence; these are offline rankings. In an idealized repair simulation, a queried wrong-gloss prediction is replaced by its reference gloss only if the correct label is displayed (\emph{candidate-only}), or if perfect typed input is additionally allowed (\emph{typing}). A separate \emph{repair oracle} asks first the predictions that the active condition can relabel correctly, so it may skip errors that the error-selection oracle asks (Figure~\ref{fig:timeline}). Segment matching, insertions, and misses remain unchanged. These are potential label-correction gains, \emph{not} observed user outcomes or translation improvements.

\section{Findings: What Limits Error Repair?}
\label{sec:findings}

\begin{figure*}[tbp]
\centering
\includegraphics[width=\textwidth]{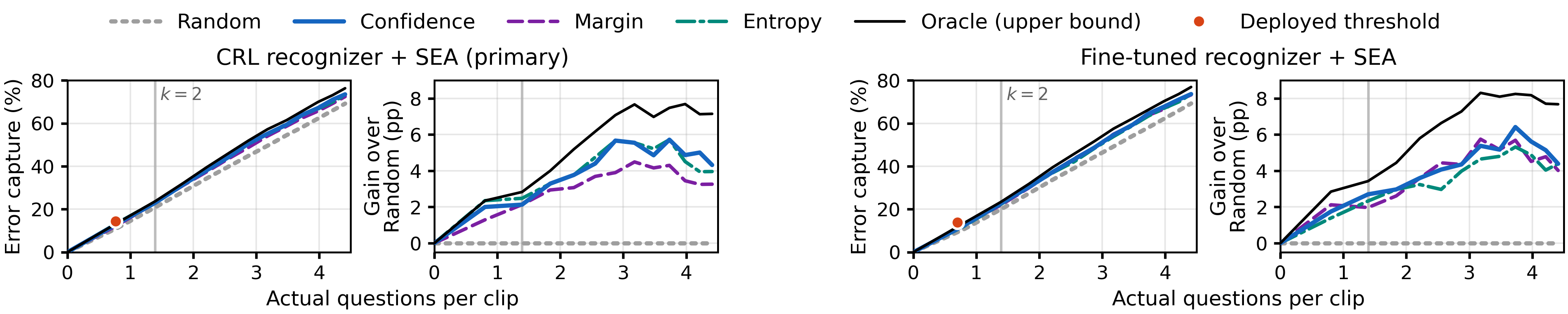}
\caption{\textbf{Budget curves.} Predicted-segment error capture (first and third panels) and each policy's capture minus Random's at the same cap, in percentage points (second and fourth), versus actual mean questions per clip under per-clip caps. Left pair: CRL recognizer + SEA; right pair: fine-tuned recognizer + SEA.}
\Description{Four line plots in one row. The left pair uses the CRL recognizer with SEA and the right pair the fine-tuned recognizer with SEA; in every panel the horizontal axis is the actual mean number of questions per clip. The first and third panels show predicted-segment error capture for random, confidence, margin, entropy, and oracle selection, with the deployed threshold as a point; the curves rise almost together. The second and fourth panels show each policy's capture minus Random's at the same cap, in percentage points: the uncertainty-based policies gain up to about 6 points over Random and the oracle up to about 8.}
\label{fig:budget}
\end{figure*}

\noindent\textbf{(1) Question budgets limit coverage.}\label{sec:selection} The primary pipeline generates 357 predicted intervals: 74 correct, 140 wrong-gloss, and 143 insertions (79.3\% erroneous). At $k=2$, Confidence asks 78 questions across 56 clips (1.39/clip), with 83.3\% query precision and 23.0\% error capture, versus 75.6\% and 20.8\% for Random. The capture difference is 2.1 percentage points (paired clip-bootstrap 95\% CI: 1.1--3.5); the same-budget error-selection oracle captures only 23.7\%. Moreover, 13 clips with at least 11 predictions contain 75\% of predicted-segment errors, yet each receives at most two questions. Even near-oracle ranking therefore leaves most errors unasked, especially in longer clips. The ceiling is specific to these proposals and budgets. In Figure~\ref{fig:budget}, even the oracle needs about 2.9 questions per clip to capture half of the errors.

\smallskip
\noindent\textbf{(2) Selected errors may lack usable corrections.}\label{sec:repair} Repair opportunities drop out in steps. At $k$ = 2, Confidence queries 65 of the 283 erroneous predictions and 13 correct predictions. Of these 65, 33 are insertions, which label replacement cannot fix, and 32 are wrong-gloss predictions, of which only 8 show the reference gloss among the five candidates; 6 of the other 24 references lie outside the recognition vocabulary. Over all predictions, Table~\ref{tab:repair} shows that only 34 of 140 wrong-gloss predictions have the reference gloss among the five candidates. Of 87 missed reference signs, 37 overlap no predicted interval and are therefore unqueryable by a prediction-ranking policy. Among insertions, 45 appear as fragments of a sign matched elsewhere and may require deletion or merging, neither of which CRL explicitly supports. The action mapping describes available interface operations, not successful user repairs.

\begin{table}[tb]
\caption{\textbf{Operational error types and correction routes} on 56 clips. ``Asked'' uses Confidence at $k=2$; miss queries count a queried overlapping prediction. The prediction-error and missed-reference denominators differ. ``Partial'' means replay without a deletion/out-of-target action.}
\label{tab:repair}
\centering\footnotesize
\begin{tabularx}{\linewidth}{@{}l>{\raggedright\arraybackslash}Xrr>{\raggedright\arraybackslash}p{0.21\linewidth}c@{}}
\toprule
Error & Condition & $n$ & Asked & Potential action & Offered\\
\midrule
Wrong & Gold in top five & 34 & 8 & Select candidate & Yes\\
gloss & In vocabulary, unshown & 79 & 18 & Type gloss & Yes\\
& Out of vocabulary & 27 & 6 & Type gloss & Yes\\
\midrule
Insertion & No target overlap$^{*}$ & 61 & 17 & Review/delete & Partial\\
& Fragment of another sign & 45 & 12 & Merge/delete & No\\
& Overlaps unmatched target & 37 & 4 & Edit boundary & Yes\\
\midrule
Miss & Merged into matched segment & 24 & 9 & Multi-sign choice & Yes\\
& Only unmatched segments overlap & 26 & 5 & Edit boundary & Yes\\
& No proposal overlaps & 37 & 0 & Insert sign & No\\
\bottomrule
\end{tabularx}
\par\vspace{2pt}\raggedright\scriptsize $^{*}$Fifty of these 61 intervals overlap annotations excluded from the evaluation target.
\end{table}

\begin{figure}[tbp]
\centering
\includegraphics[width=\linewidth]{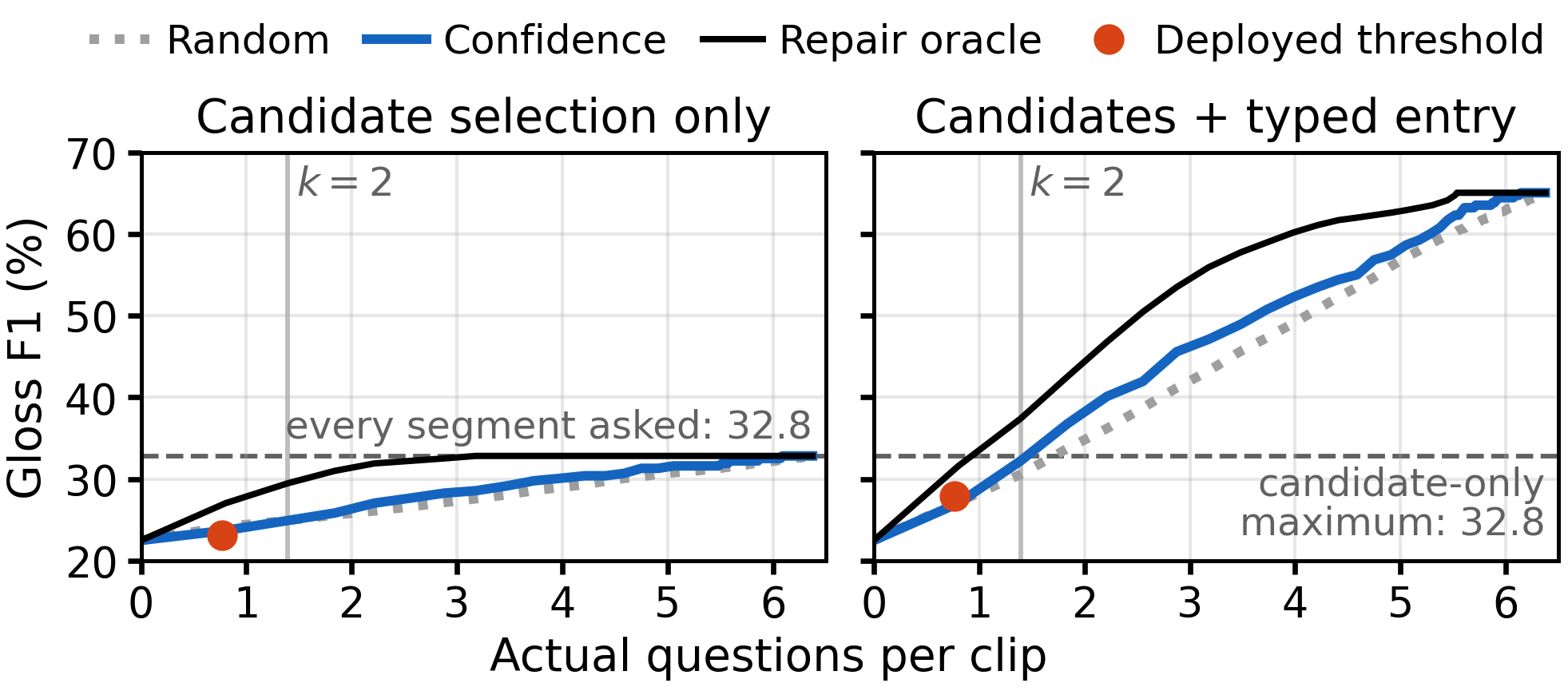}
\caption{\textbf{Idealized correction curves} on 56 clips: gloss F1 versus average questions per clip. Left: displayed-candidate selection only; right: perfect typed gloss entry also allowed. The repair oracle selects correctable predictions under a matched cap; the deployed threshold policy is shown separately. Insertions, misses, and interval boundaries are unchanged, so these are not observed human correction results.}
\Description{Two line plots show that candidate-only correction saturates near 32.8 F1 while perfect typed entry permits up to 65.0 F1 when every segment is queried.}
\label{fig:repairf1}
\end{figure}

The repair simulation quantifies the effect of available actions. Without correction, gloss F1 is 22.5. Because only eight asked wrong-gloss predictions show their reference label, candidate-only editing reaches 24.9 F1, equal to Random despite Confidence's better error selection. Perfect typed entry corrects all 32 and raises F1 to 32.2 (Random: 30.6; repair oracle: 37.4). Even asking every interval yields only 32.8 with candidate selection, versus 65.0 with typing (Figure~\ref{fig:repairf1}). These are ideal-response upper bounds: insertion and miss errors remain unchanged and typing effort is unmeasured. We simulate only label replacement because its outcome follows from the reference label alone. A boundary edit or multi-sign choice depends on the marked span and its re-recognition, which offline replay cannot determine; CRL offers no deletion.

\smallskip
\noindent\textbf{(3) Annotation scope complicates error interpretation.} Of 61 insertion predictions overlapping no evaluation-target gloss, 50 overlap annotations excluded from that target, including simultaneous non-dominant-hand glosses, non-lexical labels, and adjacent-sentence context. On 94 development clips, excluded annotations cover 74.6\% of these insertion durations versus 40.3\% of all time outside target signs (34.3-point contrast, 95\% CI 27.7--41.0). Moreover, only 17.0\% of simultaneous non-dominant-hand glosses occur among displayed candidates, compared with 47.3\% of dominant-hand target glosses. An apparent insertion may overlap signing, and candidate lists may omit simultaneous non-dominant-hand glosses. Overlap shows only that annotated activity lies in the interval, not that the prediction recognized it: of the seven test insertions aligned with a non-dominant-hand gloss at IoU $\geq0.3$, only one displays that gloss as top-1 (\emph{END} in Figure~\ref{fig:timeline} is one of the six that do not). Video checks by two co-authors (12 error-type cases and 20 hand-activity intervals) assessed type consistency and hand activity, not sign identity. Audit definitions were frozen before development-set analysis, but shared sessions and signers make this \emph{within-corpus replication}, not independent validation. See Appendix~\ref{app:hands} for the full audit.

\section{Discussion and Conclusion}
\label{sec:discussion}
Our audit suggests three interface priorities: length-sensitive budgets or signer-initiated review; free-form editing with deletion, merging, and missed-sign insertion; and hand-aware review beyond the single gloss evaluation target. These are design hypotheses, not demonstrated accessibility benefits.

Recognition accuracy affects some findings more than others. The 79.3\% error rate partly reflects strict single-stream scoring: 45 errors are fragments of signs matched elsewhere, and 50 lie on annotation outside the evaluation target. A more accurate pipeline (fine-tuned SignRep recognizer and TCN boundary tagger; 68.0\% erroneous) shows the same pattern: at $k=2$, Confidence captures 25.6\%, versus 22.1\% (Random) and 26.5\% (oracle). Better recognition would ease the budget limit and raise candidate coverage, but it would not add missing edit actions or change the evaluation target.

The study is retrospective, limited to two evaluation sessions of one corpus, a high-error recognizer, and error subtypes with limited manual validation; person-level signer independence is unverified. Additional pipelines provide within-corpus sensitivity checks, not external validation. Idealized typing presumes perfect gloss knowledge and cannot establish correction success, user effort, or sentence-level communication benefits. Gloss F1 ignores how the LLM treats errors: it may absorb fragments or non-lexical insertions but turn a wrong gloss or missed sign into another sentence. Future studies with Deaf KSL signers should evaluate correction success by error type, task time, and the fidelity of generated sentences under matched budgets. Thus, effective clarification requires both finding errors and enabling the corresponding repairs.

\FloatBarrier
\smallskip
\noindent\textbf{AI usage statement.} Generative AI tools were used for language editing and as coding assistants during implementation, experiment scripting, and debugging. The authors reviewed AI-assisted text and code, verified the reported experimental results, and take full responsibility for the scientific claims.

\begin{acks}
This work was supported by the National Research Foundation of Korea (NRF) grant funded by the Korea government (MSIT) (No. RS-2026-25499022) and by WISET through the MSIT-funded Team Research Program for female engineering students (WISET-2026-187). We used the NIKL Korean Sign Language Annotated Corpus 2023 (v1.1) and 2024 (v1.0).
\end{acks}

\bibliographystyle{ACM-Reference-Format}
\bibliography{references}

\startappendix
\section{Extended Related Work}
\label{app:relatedwork}

\subsection{Sign Language Recognition, Translation, and Segmentation}
\label{app:rw-sign}
Sign recognition and translation address related but different outputs: a recognized gloss sequence is not itself a translation into a spoken language. Neural Sign Language Translation~\cite{camgoz2018neural} and Sign Language Transformers~\cite{camgoz2020transformers} develop video-to-text and joint recognition--translation approaches. WLASL supports isolated word-level ASL recognition~\cite{li2020wlasl}, whereas How2Sign provides multimodal continuous ASL data~\cite{duarte2021how2sign}. For KSL, the SSL disaster-safety benchmark examines gloss tokenization and translation~\cite{kim2024ssl}. These resources differ in language, recording context, and task; using conversational KSL here does not establish cross-language generalization or a new recognition benchmark.

Temporal proposals and representations determine which portions of continuous input become available for review. Moryossef et al.\ study linguistically motivated sign and sentence segmentation~\cite{moryossef2023segment}; SEA combines segmentation, representations, and alignment to associate subtitles with signing~\cite{jiang2026sea}; and SignRep learns visual sign representations through self-supervision~\cite{wong2025signrep}. CRL uses these components rather than claiming their underlying methods as contributions. Gloss-free SpaMo combines spatial and motion features with an LLM~\cite{hwang2025spamo}, while contextual translation incorporates information beyond the current signing sequence~\cite{jang2025context}. Grounding or Guessing? examines visual signals for hallucination detection in sign translation~\cite{hamidullah2026grounding}. Such work motivates distinguishing fluent output from reliable visual evidence. Our evaluation concerns predicted gloss segments, their uncertainty, and available correction actions; it neither evaluates downstream translation fidelity nor shows that gloss-based review is preferable to other interfaces.

\subsection{Confidence Estimation and Selective Prediction}
\label{app:rw-selective}
Hendrycks and Gimpel establish maximum softmax probability as a baseline for detecting misclassified and out-of-distribution examples~\cite{hendrycks2017baseline}. Geifman and El-Yaniv construct selective classifiers from trained networks~\cite{geifman2017selective}, and SelectiveNet jointly learns prediction and rejection~\cite{geifman2019selectivenet}. These approaches trade coverage for the reliability of retained predictions. Calibration addresses a different property: whether reported probabilities correspond to empirical correctness frequencies~\cite{guo2017calibration}. Our confidence, log-probability-margin, and entropy comparisons assess error ranking; the AUC and budgeted-selection results do not establish calibration or a new uncertainty estimator.

Evaluation must also separate a score's ranking quality from the operating point and the recognizer's error prevalence. Traub et al.\ identify problems with common multi-threshold selective-classification metrics and propose a generalized risk--coverage measure~\cite{traub2024flaws}. We do not claim to implement that metric. Instead, we compare policies on the same predicted segments with matched per-clip question caps and report query precision, predicted-segment error capture, unasked error rate, and a cap-matched oracle. This operationalization makes explicit how few additional errors could be selected without increasing the budget. Unlike rejection, a question initiates an intended interaction whose success depends on what the user can see and change. A ranking over existing proposals also cannot select a gold sign with no overlapping proposal. These are properties of the evaluated pipeline and action space, not evidence that confidence-based methods are generally unsuitable for clarification.

\subsection{Clarification and Interactive Error Repair}
\label{app:rw-repair}
Mixed-initiative interface principles connect automated inference with direct user manipulation~\cite{horvitz1999mixed}. Human--AI interaction guidelines emphasize appropriate timing, user correction, and handling uncertainty~\cite{amershi2019guidelines}. Spoken-dialogue research by Bohus and Rudnicky compares non-understanding recovery strategies and their relationships to subsequent user responses~\cite{bohus2005recovery}. Together, these perspectives motivate separating the decision to ask from the response options and the recovery process, rather than equating a well-selected prompt with a repaired message.

Conversational repair also depends on the participants and setting. Dingemanse et al.\ analyze repair initiators across languages and describe a preference for specificity when addressing a communication problem~\cite{dingemanse2015repair}. Byun et al.\ examine repair sequences in cross-signing encounters~\cite{byun2018crosssigning}; this is evidence about human interaction, not a validation of machine-generated KSL clarification. PopSignAI connects ASL recognition with an interactive learning game for novice signers~\cite{martin2026popsignai}, a different goal and population from reviewing continuous conversational recognition. CRL contributes an offline comparison of what its policies expose and what its interface permits. Its error-to-action mapping identifies possible mismatches, such as candidate selection for an error that instead calls for deletion or boundary adjustment. It does not establish that the proposed action is understandable, preferred, or successful, and its completed-clip rankings do not test interruption timing during live conversation.

\subsection{Deaf-Centered Interaction and Scope of This Study}
\label{app:rw-deaf}

An interdisciplinary account by Bragg et al.\ emphasizes the need to connect technical, linguistic, HCI, and Deaf-cultural expertise~\cite{bragg2019interdisciplinary}. Yin et al.\ argue for linguistically informed inclusion of signed languages in NLP~\cite{yin2021signed}. The FATE analysis of sign-language datasets examines stakeholder rights and ethical responsibilities~\cite{bragg2021fate}, while Fox et al.\ identify language-specific knowledge and meaningful Deaf involvement as central practices for sign-language technology research~\cite{fox2025practices}. These works provide a basis for limiting claims, not evidence that the present prototype has already fulfilled participatory-design goals.

Evidence from adjacent accessibility systems further cautions against inferring benefit from uncertainty displays alone. In studies of automatic speech-recognition captions, Berke et al.\ found that Deaf and hard-of-hearing participants' preferences and concerns about distraction complicated the presentation of word-level confidence~\cite{berke2017captions}. That result concerns spoken-language captioning, not KSL recognition, so it is not transferred here as a user finding. It motivates evaluating how people actually inspect and correct uncertain outputs. Our study uses existing KSL corpus recordings, recruits no new participants, and does not measure communication success, cognitive effort, or acceptance of typed gloss correction. Gloss annotations and typed labels may omit distinctions important in signed interaction. Consequently, the proposed correction actions and budget adaptations remain hypotheses for research conducted with Deaf signers, rather than established accessibility benefits or a replacement for interpreting services.

\section{Dataset and Annotation Protocol}
\label{app:data}

\noindent\textbf{Corpus.}
The NIKL Korean Sign Language Corpus records two-signer conversations and provides, for each sentence, a Korean translation and gloss annotations for the dominant and the non-dominant hand with start and end times in milliseconds. We use the 2023 release (version 1.1, 7 sessions) and the 2024 release (version 1.0, 8 sessions)~\cite{nikl2024ksl}; the 15 sessions (12 from Seoul, 1 from Gangwon, 2 from Gyeongnam) contain 2,405 sentences, and each session has one video per signer. Thirteen sessions (26 signer IDs, 2,242 sentences) are used for training and two sessions (VDMT1524021408 and VDMT1525022913; 4 signer IDs, 163 sentences) are held out. Of the 26 training signer IDs, 23 are right-dominant and 3 left-dominant; all held-out signers are right-dominant.

\noindent\textbf{Training tokens.}
A training token is a dominant-hand gloss interval, or a non-dominant-hand interval when only that hand signs, whose gloss is in the vocabulary and whose duration is 150--4,000\,ms. The 13 training sessions yield 10,575 candidate tokens; 253 overlap one of the 40 demonstration sentences or the 300\,ms before or after it and were removed, leaving 10,322 tokens (9,985 dominant-hand and 337 non-dominant-hand-only tokens). Mapping token times back to sentence intervals assigns them to about 2,126 sentences. The recognition vocabulary is the 1,371 glosses with training tokens; pointing glosses (e.g., the first-person and the non-first-person index signs) keep their annotated variants as separate classes. The demonstration sentences and their $\pm300$\,ms context were also excluded from the sign dictionary, the frequency prior, and all tuning.

\noindent\textbf{Features and clips.}
MediaPipe Holistic~\cite{lugaresi2019mediapipe} provides body, hand, and face landmarks for every frame; the pose stream feeds the SEA segmenter, which outputs per-frame sign and sentence boundary log-probabilities (12 values per frame)~\cite{jiang2026sea,moryossef2023segment}. SignRep~\cite{wong2025signrep} (Hiera-B backbone) embeds every 16-frame RGB window (center crop, $224\times224$) into a 768-dimensional vector; window features are computed with stride 1 and L2-normalized. Evaluation clips are single sentences cut from the original videos with 300\,ms of padding on each side (720p, 30\,fps). Table~\ref{tab:splits} summarizes the splits.

\begin{table*}[tbp]
\caption{Data splits. Gold glosses are lexical dominant-hand glosses plus non-dominant-hand glosses that overlap no dominant-hand annotation (45, 12, and 12 of the development, test, and seen-session gold); ``demo'' clips are the 40 demonstration sentences excluded from training, the dictionary, the prior, and tuning.}
\label{tab:splits}
\centering\small
\begin{tabularx}{\linewidth}{@{}l>{\raggedright\arraybackslash}X>{\raggedright\arraybackslash}Xr>{\raggedright\arraybackslash}X@{}}
\toprule
Split & Sessions & Units & Gold & Use \\
\midrule
Training & 13 training sessions & 10,322 tokens ($\approx$2,126 sentences) & -- & recognizer and tagger weights \\
Development & 2 held-out sessions & 94 clips & 1,368 & thresholds, checkpoint, decoding \\
Test & 2 held-out sessions & 56 clips (41 + 15 demo) & 301 & primary analysis \\
Seen-session & 7 training sessions & 25 demo clips & 292 & secondary check only \\
\bottomrule
\end{tabularx}
\end{table*}

\section{Recognition Pipeline and Prototype}
\label{app:models}

\noindent\textbf{Model training.}
Three components were trained for this project (Table~\ref{tab:training}): the MLP head of the CRL recognizer, the fine-tuned recognizer, and the TCN tagger. The SignRep backbone and the SEA segmentation model were used as released, except for the two SignRep stages updated in the fine-tuned recognizer. All weight training used only the 13 training sessions, with the demonstration sentences and their $\pm300$\,ms context removed; no clip from the held-out sessions was used to fit weights, although the development set was used to choose the tagger snapshot. After its settings were chosen, each final model was fit on all 13 training sessions. Because the tagger takes the fine-tuned recognizer's features as input, it was trained after that recognizer. All training of these components was completed before the present analysis. In the recognition, segmentation, and question-policy analyses, every model was used for inference only, and no weights were trained or updated; the only settings newly chosen there were the question thresholds of the two robustness pipelines, selected on the development set (Appendix~\ref{app:design}). The auxiliary hand-activity detector of the hand-aware audit (Appendix~\ref{app:hands}) is the only model fitted during the analysis, on the training sessions only.

\begin{table*}[tbp]
\caption{Trained components. All were trained on the 13 training sessions without the demonstration sentences and their $\pm300$\,ms context, before the present analysis, and were used for inference only in it.}
\label{tab:training}
\centering\small
\begin{tabularx}{\linewidth}{@{}l>{\raggedright\arraybackslash}X>{\raggedright\arraybackslash}X>{\raggedright\arraybackslash}X@{}}
\toprule
Component & Trained parameters and data & How settings were chosen & Final model \\
\midrule
CRL recognizer & MLP head on frozen SignRep features of the 10,322 training tokens & Hyperparameters by leave-one-session-out cross-validation over the 13 training sessions & All 13 sessions, 60 epochs \\
Fine-tuned recognizer & Last two SignRep stages and a head initialized from a frozen-feature head, on the same tokens & Variant (last stage, last two stages, or whole backbone) and epoch count by top-1 accuracy on two training sessions, training on the other 11 (26.1\% versus 23.4\% for frozen features) & All 13 sessions, 10 epochs \\
TCN tagger & Whole tagger, from fine-tuned-recognizer window features and SEA outputs, on the training-session sentences that do not overlap a demonstration sentence & Snapshot by gloss F1 on the development set, among snapshots from epochs 1 to 20 & All 13 sessions, 20 epochs; epoch-12 snapshot \\
\bottomrule
\end{tabularx}
\end{table*}

\noindent\textbf{CRL recognizer.}
For a segment, the SignRep window features starting inside the segment (stride 2) are averaged and L2-normalized; segments shorter than one window are centered on a single window. An MLP head (768--1,024--1,371, GELU, dropout 0.5) is trained on the frozen features of the 10,322 training tokens with AdamW (learning rate $10^{-3}$, weight decay 0.05) and a one-cycle schedule for 60 epochs. The 20 most probable glosses and the pointing variants are re-sorted by
\[
 s(g)+\lambda\log\frac{\operatorname{count}(g)+\alpha}{N+\alpha V},
\]
with $\lambda=0.05$ and $\alpha=0.5$, where $s(g)$ is the recognizer log-probability, $\operatorname{count}(g)$ and $N$ are gloss and total counts in the annotations of the training sessions (held-out sessions excluded), and $V$ is the vocabulary size; the top five are shown, and $s$ of the displayed top-1 gloss is the question signal.

\noindent\textbf{Segmentation.}
SEA uses the E1s-1 model with begin (B) and outside (O) thresholds of 60 and 40 (percent) and a 3-frame minimum segment. The TCN boundary tagger takes the L2-normalized SignRep window features of the fine-tuned recognizer (768) concatenated with the SEA log-probabilities (12), applies input dropout 0.1, projects to 256 dimensions, and passes them through two dilated residual 1D-convolution blocks (kernel 3, dilation 1 and 2, layer normalization, dropout 0.3) to frame-level activity, start, and end probabilities. Targets are 1 inside signs for activity and Gaussian bumps ($\sigma=2$ frames) at the nearest start and end frames. It is trained with AdamW (learning rate $10^{-3}$, weight decay 0.01), a one-cycle schedule, batch size 16, and 160-frame crops on all 13 training sessions for 20 epochs; the epoch-12 snapshot was chosen on the development set. Decoding keeps runs of activity above 0.6, splits them after end-probability peaks above 0.4 (start peaks disabled), and drops segments shorter than 3 frames.

\noindent\textbf{Fine-tuned recognizer.}
The last two SignRep stages and a head initialized from the frozen-feature head are fine-tuned for 10 epochs with label smoothing 0.1 (backbone learning rate $5\times10^{-5}$, head $3\times10^{-4}$, weight decay 0.05, batch size 4 with 8-step accumulation; temporal jitter of $\pm6$ frames, window sampling, and mild spatial transforms, no flips). This variant was chosen over fine-tuning only the last stage or the whole backbone by top-1 accuracy on two training sessions held out for validation, with training on the other 11 (validation top-1 26.1\% versus 23.4\% for frozen features); it was then retrained on all 10,322 tokens of the 13 training sessions. Table~\ref{tab:parameters} summarizes the parameters. On the 81-clip continuous test set of the earlier report (the test set plus the seen-session set), gloss F1 was 26.79 for the CRL pipeline, 30.53 with the fine-tuned recognizer and SEA, 35.66 with the TCN tagger, and 44.69 for the fine-tuned recognizer with gold boundaries.

\begin{table*}[tbp]
\caption{Model components and parameters.}
\label{tab:parameters}
\centering\small
\begin{tabularx}{\linewidth}{@{}l>{\raggedright\arraybackslash}X@{}}
\toprule
Component & Setting \\
\midrule
Landmarks, boundaries & MediaPipe Holistic; SEA E1s-1, thresholds 60/40, minimum 3 frames \\
Visual features & SignRep Hiera-B, 16-frame windows, $224\times224$ center crop, 768 dimensions, stride 1, L2-normalized \\
CRL recognizer & MLP 768--1,024--1,371, GELU, dropout 0.5; AdamW, learning rate $10^{-3}$, weight decay 0.05, one-cycle schedule, 60 epochs \\
Candidate reranking & top 20 + pointing variants; $\lambda=0.05$, $\alpha=0.5$; top 5 shown \\
Fine-tuned recognizer & last two SignRep stages; 10 epochs; learning rate $5\times10^{-5}$ (backbone) / $3\times10^{-4}$ (head); label smoothing 0.1 \\
TCN tagger & 780-dimensional input projected to 256; 2 dilated residual blocks (kernel 3, dilation 1 and 2), dropout 0.3; AdamW, learning rate $10^{-3}$, weight decay 0.01 \\
TCN decoding & activity $>0.6$, end peaks $>0.4$, start peaks off, minimum 3 frames; epoch-12 snapshot \\
Question thresholds & CRL $-1.81$; fine-tuned + SEA $-2.294$; fine-tuned + TCN $-2.188$ (all chosen on development data) \\
\bottomrule
\end{tabularx}
\end{table*}

\noindent\textbf{Prototype.}
The CRL web prototype runs in desktop and mobile browsers. It streams a recorded clip to a backend that segments and recognizes it and queues prompts one at a time (at most nine per utterance). The confirmation dialog loops the segment with 200\,ms of context on each side, supports $0.5\times$ playback and boundary editing (the edited span is re-recognized), and offers confirmation, candidate selection (with dictionary meanings and exemplar videos from other signers), selection of up to three signs, and typed entry with dictionary autocompletion. A separate re-sign prompt appears when the signing hand is tracked in fewer than half of a segment's frames; it is not part of the analyzed policies. The confirmed and accepted glosses, with their dictionary meanings, are sent to an LLM (Claude), which generates a Korean sentence; in the English mode used for Figure~\ref{fig:crl}, interface text, glosses (with English labels, meanings, and synonyms prepared for the whole dictionary), and the generated sentence are shown in English.

\noindent\textbf{Conversation mode and demonstration.}
The conversation mode shows a chat log in which the hearing person's turns arrive by speech recognition or keyboard and are read aloud, and the signer's turns arrive as recorded KSL clips that go through recognition and confirmation. Each signed message is tagged with the number of confirmation prompts, the corrections made, and any typed glosses, and its glosses link to a dictionary sheet with exemplar videos from other signers. Quick phrases cover frequent requests (e.g., asking the other party to repeat or to write). For sentence generation in this mode, the LLM also receives the situation, an optional interpretation guide, the previous turns, and dictionary synonyms, and is asked to resolve what each pointing sign refers to without adding facts. Two scripted scenarios, built from NIKL clips whose content matches a post-accident insurance call (four signed turns) and a taxi booking (one signed turn), run end to end with a scenario button. Analysis reports and a recorded walkthrough are available on the project page (\url{https://junghyun-dia.github.io/ksl-repair-audit/}).

\section{Evaluation and Error Taxonomy}
\label{app:design}
\noindent\textbf{Evaluation sets and pre-specification.}
The development set (94 clips), the 41 nondemonstration test clips, and the 40 demonstration clips share no sentence. The development set was used earlier to choose the tagger checkpoint, decoding, the CRL threshold, and application settings, so it is not a test set. The test set combines the 41 nondemonstration clips with the 15 demonstration clips from the held-out sessions. The 25 demonstration clips from training sessions (the seen-session set) overlap the training data at the session and signer level and are used only as a secondary check. Held-out sessions are separated by signer ID, but two training sessions share pair identifiers and demographic information with them, so the same person may appear under different IDs. Before any policy was evaluated on the test set, the saved per-segment outputs were re-scored with the deployed code and reproduced the earlier results (continuous gloss F1 26.79, 30.53, and 35.66; AUC 0.779 on the development set; the 40-clip confusion table of 72 questions with 68 errors), and the pipelines, policies, budgets, thresholds, measures, and bootstrap settings were written to a configuration file that was not changed afterwards. One earlier choice predates this split: the prior weight $\lambda$ was tuned on held-out nondemonstration sentences, which may include the nondemonstration test clips. The same prior setting applies to all compared policies; however, using a common setting does not rule out effects of the earlier tuning on these comparisons. Recognition on these clips may be optimistic.

\noindent\textbf{Why a confidence signal.}
In the preliminary analysis on gold-boundary tokens of the held-out sessions, blurring both hands lowered the CRL recognizer's top-1 accuracy by 30.0 points, whereas blurring the mouth (+0.02) or the eyes ($-0.21$) changed it by amounts whose 95\% intervals include zero; this does not mean that non-manual signals are linguistically unimportant. On the development set (1,571 SEA segments, 75.7\% erroneous), top-1 log-probability separated erroneous from correct segments with AUC 0.779 (95\% CI 0.747--0.808), whereas right-hand tracking rate (0.521), wrist speed (0.533), and hand--face overlap (0.506) were near chance.

\noindent\textbf{Policies, budgets, and thresholds.}
Confidence ranks segments by ascending log-probability of the displayed top-1 gloss; margin by the ascending gap between the recognizer's top-1 and top-2 log-probabilities over the full vocabulary; entropy by the descending entropy of the full 1,371-class recognizer distribution. Random selection is averaged over 1,000 draws per clip, and the oracle asks wrong or inserted segments first (ties by confidence). Ranked policies receive the same budget of at most $k$ questions per clip ($k=1,2,3$ and the full curve).
Each pipeline's threshold maximizes error capture on the development set subject to at most two questions per clip on average over the development set (not a per-clip cap) and at most 10\% of correct segments asked; the CRL pipeline keeps its deployed value. The threshold-policy evaluation counts all qualifying segments; the prototype's nine-prompt queue limit (Appendix~\ref{app:models}) is not applied to these offline results, and no test clip reaches it. Confidence intervals use 1,000 paired clip-bootstrap resamples (seed 0) applied identically to all policies. For error-detection AUC, higher scores indicate greater error likelihood: we negate confidence and margin and use entropy directly (ties count one half); AUC intervals use 300 resamples.

\noindent\textbf{Error-type heuristics.}
A wrong-gloss segment is typed by the position of its gold gloss: among the five shown candidates, elsewhere in the vocabulary, or outside it. An insertion is labeled \emph{no-gold-overlap} if it overlaps no evaluation-gold interval, a fragment if every gold sign it overlaps is matched to another segment, and boundary otherwise (it overlaps an unmatched gold sign with IoU below 0.3). A missed gold sign is undetected if no predicted segment overlaps it, merged if it lies inside a segment matched to another sign, and boundary otherwise; a miss counts as asked when an overlapping segment is asked. For each of the three insertion and three miss types, the first two test clips in clip order that contain the type were selected (12 cases from five nondemonstration clips) and rendered with their gold and predicted timelines; two co-authors independently compared each case with the video, with its automatic type shown. One judged all 12 types consistent with the video. The other judged 9 consistent, could not decide the two merged misses because they could not tell whether the interval contained distinct signs, and judged one no-gold-overlap insertion inconsistent because signing appeared to continue there. Both no-gold-overlap insertions in this sample lie entirely within non-lexical labels that our evaluation target excludes (a beckoning gesture and Korean fingerspelling), which the renderings did not show; one co-author described them from the video as a non-sign gesture and probable fingerspelling. This check is too small to estimate the accuracy of the heuristics.

\section{Additional Selection and Repair Results}
\label{app:results}

\begin{table*}[tbp]
\caption{CRL recognizer + SEA on 56 test clips (357 predicted segments, 283 errors). Ranked policies use at most two questions per clip. Capture includes paired clip-bootstrap 95\% CIs. The threshold row uses a different question count.}
\label{tab:policies}
\centering
\small
\begin{tabular}{@{}lrrrrr@{}}
\toprule
Policy & Q/clip & Precision & Capture [95\% CI] & Unasked error & AUC \\
\midrule
Random & 1.39 & 75.6\% & 20.8\% [14.8, 31.2] & 80.3\% & -- \\
Confidence & 1.39 & 83.3\% & 23.0\% [16.6, 34.6] & 78.1\% & 0.763 \\
Margin & 1.39 & 83.3\% & 23.0\% [16.6, 34.6] & 78.1\% & 0.728 \\
Entropy & 1.39 & 84.6\% & 23.3\% [16.9, 34.3] & 77.8\% & 0.757 \\
Oracle upper bound & 1.39 & 85.9\% & 23.7\% [17.1, 35.5] & 77.4\% & -- \\
\midrule
Threshold ($\theta=-1.81$) & 0.77 & 95.3\% & 14.5\% [11.0, 18.5] & 77.1\% & -- \\
\bottomrule
\end{tabular}
\end{table*}

\begin{table*}[tbp]
\caption{Robustness on the test set at $k=2$: error prevalence; capture and precision (\%) of random (R), confidence (C), and oracle (O); paired C--R capture difference with 95\% CI; confidence AUC; and deployed threshold performance (questions/clip, precision, capture).}
\label{tab:robustness}
\centering\small
\begin{tabular}{@{}lrrrrr@{}}
\toprule
Pipeline & Errors & Capture R/C/O & Precision R/C/O & C--R [95\% CI] & AUC \\
\midrule
CRL + SEA & 283/357 & 20.8/23.0/23.7 & 75.6/83.3/85.9 & 2.1 [1.1, 3.5] & 0.763 \\
Fine-tuned + SEA & 273/357 & 20.0/22.7/23.4 & 70.0/79.5/82.1 & 2.7 [1.3, 4.6] & 0.785 \\
Fine-tuned + TCN & 234/344 & 22.1/25.6/26.5 & 58.7/68.2/70.5 & 3.6 [2.3, 5.3] & 0.823 \\
\bottomrule
\end{tabular}
\par\smallskip
\begin{tabular}{@{}lrr@{}}
\toprule
Pipeline & $\theta$ & Threshold: Q/clip / precision / capture \\
\midrule
CRL + SEA & $-1.81$ & 0.77 / 95.3 / 14.5 \\
Fine-tuned + SEA & $-2.29$ & 0.70 / 97.4 / 13.9 \\
Fine-tuned + TCN & $-2.19$ & 0.71 / 95.0 / 16.2 \\
\bottomrule
\end{tabular}
\end{table*}

\noindent\textbf{Robustness across pipelines.}
Table~\ref{tab:robustness} repeats the $k=2$ comparison of Table~\ref{tab:policies} for the three pipelines. A stronger pipeline lowers the error prevalence, which lowers precision for every policy; in all three, confidence beats random by 2.1--3.6 capture points and stays within one point of the oracle. These checks are not causal improvements from questioning.

\noindent\textbf{Other budgets and the excluded clips.}
Errors concentrate in long clips: the 13 test clips with 11 or more predicted segments hold 75\% of the predicted-segment errors, so a per-clip budget leaves long utterances largely unchecked. Figure~\ref{fig:budget} shows the budget trade-off; even the oracle requires about 2.9 questions per clip on average to reach half of these errors. The threshold policy of Table~\ref{tab:policies} asks 43 times and selects 41 errors (95.3\% precision, 14.5\% capture); its different question count prevents a controlled precision comparison with $k=2$. With the CRL pipeline, at most one question per clip gives capture of 13.4\% (confidence), 11.5\% (random), and 13.8\% (oracle); at most three gives 31.4\%, 28.3\%, and 32.2\%. On the 25 seen-session clips at $k=2$, confidence reaches 92.0\% precision and 19.5\% capture (random 71.0\% and 15.0\%; oracle 100\% and 21.2\%), with paired capture difference 4.5 points (95\% CI 2.6--6.7) and AUC 0.855.

\noindent\textbf{Missed signs and correction routes.}
Eleven test clips yield no prediction at all, accounting for 12 of the 37 missed gold signs that overlap no prediction. Table~\ref{tab:repair} distinguishes these situations rather than treating all misses as undetected signs. Typed entry or another correction route is required to supply a label missing from the candidates; we have not assessed whether signers can use such routes successfully.

\noindent\textbf{Candidate coverage.}
Of the 140 wrong-gloss segments of the CRL pipeline, the gold gloss is among the five shown candidates for 34 and in the recognizer's top 10, 20, and 50 for 47, 57, and 77; 27 gold glosses lie outside the vocabulary. Among the 32 wrong-gloss segments asked by confidence at $k=2$, the corresponding counts are 8 (shown), 12, 14, and 15, with 6 out of vocabulary.

\noindent\textbf{Simulated repair.}
To bound repair opportunities, an idealized signer answered the deployed CRL prototype on the 40 demonstration clips (15 test-set and 25 seen-session clips; CRL pipeline including hand-tracking prompts). For each prompt, the signer picks the gold gloss if it is among the candidates; otherwise it confirms the top-1 gloss (candidates only) or types the gold gloss (with typing). Insertions cannot be deleted. Table~\ref{tab:simulation} reports gloss F1 after repair; the simulation assumes perfect answers and does not measure user effort or benefit.

\begin{table*}[tbp]
\caption{Simulated repair on the 40 demonstration clips (548 predicted segments, 479 gold glosses).}
\label{tab:simulation}
\centering\small
\begin{tabular}{@{}lrr@{}}
\toprule
Signer answers & Questions/clip & Gloss F1 \\
\midrule
No repair (confirm every prompt) & 2.2 & 27.7 \\
Candidate selection only & 2.2 & 29.6 \\
Candidate selection or typing & 2.2 & 35.7 \\
Every segment asked, candidate selection or typing & 13.7 & 70.9 \\
\bottomrule
\end{tabular}
\end{table*}

\subsection{Matched-Budget Idealized Correction on the 56 Test Clips}
\label{app:newrepair}

\noindent\textbf{Protocol.}
The correction simulation uses exactly the 56 test clips and the CRL+SEA predictions used in Findings (1) and (2) in Section~\ref{sec:findings}. The baseline contains 357 predicted and 301 target glosses, of which 74 predictions have the correct label under the fixed interval matching; consequently, the uncorrected sequence has gloss F1 $=2\cdot74/(357+301)=22.5\%$. No recognizer weights or segment boundaries are updated. For every prediction queried by a policy, an idealized user provides its correct reference gloss only if the prediction is a \emph{wrong-gloss} segment matched to a gold interval. A queried insertion is left in place, and a missed gold sign is never inserted. The same interval matching is retained when F1 is recomputed; this is a label-only replacement, not complete transcript repair.

In the \emph{candidate-only} condition, replacement occurs only if the reference label appears among the five shown gloss alternatives. In the \emph{candidate + typed entry} condition, every queried wrong-gloss prediction can receive its reference label, including out-of-vocabulary labels. We compare random selection (1,000 randomizations per clip), confidence selection, and an \emph{action-aware repair oracle} that prioritizes predictions that can be repaired under the active condition. Policies are evaluated under the same per-clip cap $k$. In addition, the \emph{every-segment} condition queries all 357 predicted intervals, giving 6.38 questions per clip on average. The repair oracle is \emph{not} the error-selection oracle in Finding (1) in Section~\ref{sec:findings}: an insertion can be a correctly selected error without being a correctable label under this simulation.

\begin{table*}[tbp]
\caption{\textbf{Post hoc label-correction simulation} on 56 test clips. Corpus-level gloss F1, $2C/(N_{\mathrm{pred}}+N_{\mathrm{gold}})$ with counts pooled over clips; for Random, counts are averaged over 1,000 random selections per clip (corrected wrong-gloss segments in parentheses). Uncorrected gloss F1 is 22.5. Ranked policies ask at most two questions per clip (1.39 actual questions/clip); the every-segment condition asks 6.38/clip. Values are idealized upper bounds, not observed participant outcomes.}
\label{tab:newrepair}
\centering\small
\begin{tabular}{@{}lrrrr@{}}
\toprule
Available correction & Random & Confidence & Repair oracle & Every segment\\
\midrule
Candidate-only & 24.9 (8.0) & 24.9 (8) & 29.5 (23) & 32.8 (34)\\
Candidate + typing & 30.6 (26.7) & 32.2 (32) & 37.4 (49) & 65.0 (140)\\
\bottomrule
\end{tabular}
\end{table*}

\noindent\textbf{Results.}
For candidate-only corrections, 8 additional correct labels give $2\cdot(74+8)/(357+301)=24.9\%$ F1. Allowing 32 matched wrong-gloss labels to be typed raises this to $2\cdot(74+32)/(357+301)=32.2\%$ at the same confidence query budget. At the every-segment extreme, repairing all 34 wrong-gloss predictions whose reference label is displayed gives 32.8\% F1; allowing all 140 wrong-gloss labels to be corrected gives 65.0\%. These upper bounds are below 100\% because all 143 insertion predictions and 87 missed reference signs remain unchanged. The curve in Figure~\ref{fig:repairf1} includes policy comparisons across increasing $k$ and the separate deployed threshold-policy operating point.

\subsection{Separate 40-Clip Demonstration Simulation}
\label{app:oldsimnotice}
The earlier exploratory CRL simulation on 40 demonstration clips, which includes 25 clips from training sessions, is reported separately in Table~\ref{tab:simulation}. That experiment uses the deployed threshold and hand-tracking prompts rather than the matched $k=2$ test policy, so its F1 values are \emph{not} directly comparable with the 56-clip results. It is retained for traceability, not as an independent evaluation.

\section{Hand-Aware Annotation Audit}
\label{app:hands}
\noindent\textbf{Annotation layers.}
Annotation is read from the raw dominant- and non-dominant-hand tiers of the clip's signer. A non-dominant-hand token is \emph{same} if it overlaps a dominant-hand token with the same normalized label, \emph{simultaneous} if it overlaps dominant-hand tokens none of which has its label, and non-dominant-hand-only otherwise; only lexical non-dominant-hand-only tokens enter the gold, and the gold re-derived in this way equals the evaluation gold on every clip. Tokens overlapping the clip window are clipped to it, and a token belongs to the sentence if its midpoint lies inside the sentence. Besides the 12 non-dominant-hand-only gold tokens, the test sentences hold 135 lexical non-dominant-hand tokens (105 same, 30 simultaneous) and 58 labels that our preprocessing classifies as non-lexical (33 classifiers, 14 other markers, 10 gestures, 1 fingerspelling); the development sentences hold 596 (502 same, 94 simultaneous) and 165. Same tokens duplicate a dominant-hand gold sign and form no separate layer.

\begin{table*}[tbp]
\caption{Hand-aware audit of CRL + SEA, test set / development set (exploratory / prespecified within-corpus replication). Per annotation layer: tokens, and the share (\%) overlapped by any predicted segment, whose gloss is the displayed top-1 or among the five shown candidates of an overlapping segment, and overlapped by a confidence query at $k=2$. Shares are over all tokens of a layer; tokens without an overlapping segment count as not shown. Non-lexical labels have no gloss to display.}
\label{tab:hands}
\centering
\small
\begin{tabular}{@{}lrrrrr@{}}
\toprule
Annotation layer & Tokens & Overlapped & Top-1 & Shown & Asked \\
\midrule
Dominant-hand gold & 289 / 1,323 & 89.3 / 94.0 & 29.4 / 31.1 & 44.6 / 47.3 & 22.8 / 14.1 \\
Non-dominant-hand-only gold & 12 / 45 & 50.0 / 82.2 & 16.7 / 11.1 & 16.7 / 28.9 & 16.7 / 24.4 \\
Simultaneous non-dominant-hand & 30 / 94 & 86.7 / 100 & 6.7 / 3.2 & 16.7 / 17.0 & 26.7 / 27.7 \\
Non-lexical, either hand & 58 / 165 & 79.3 / 78.8 & -- & -- & 31.0 / 18.2 \\
\bottomrule
\end{tabular}
\end{table*}

\noindent\textbf{Insertion categories.}
Each insertion that overlaps no gold sign is assigned to the first applicable category: temporal IoU $\geq 0.3$ with a lexical non-dominant-hand token of the sentence (split by whether the displayed top-1 is that gloss), any overlap with such a token, a lexical token of the adjacent sentence in the padding, a non-lexical label, or none (Table~\ref{tab:hands-ins}). In the test set, 50 of the 61 insertions that overlap no gold sign overlap such annotation: 17 a lexical non-dominant-hand gloss, 27 a non-lexical label, and 6 a gloss of the adjacent sentence. This annotation covers 75.7\% of their duration but only 39.2\% of all clip time outside gold signs. The coverage contrast weights insertions by duration; a category requires only some overlap.

\begin{table*}[tbp]
\caption{Insertions of CRL + SEA that overlap no gold sign, by the first annotation outside the evaluation target that they overlap: count and confidence queries at $k=2$ (test, development), and the hand-activity detector's verdict over both sets.}
\label{tab:hands-ins}
\centering\small
\begin{tabular}{@{}lrrrrr@{}}
\toprule
Overlapped annotation & Test & Asked & Development & Asked & Hand active \\
\midrule
Non-dominant-hand gloss, IoU $\geq 0.3$, displayed as top-1 & 1 & 0 & 0 & 0 & 1/1 \\
Non-dominant-hand gloss, IoU $\geq 0.3$, other top-1 & 6 & 3 & 9 & 1 & 13/15 \\
Non-dominant-hand gloss, IoU $<0.3$ & 10 & 1 & 31 & 4 & 39/41 \\
Adjacent-sentence gloss & 6 & 2 & 33 & 5 & 38/39 \\
Non-lexical label & 27 & 7 & 65 & 8 & 87/92 \\
None & 11 & 4 & 41 & 4 & 47/52 \\
\midrule
Total & 61 & 17 & 179 & 22 & 225/240 \\
\bottomrule
\end{tabular}
\end{table*}

\noindent\textbf{Protocol.}
Finding (3) in Section~\ref{sec:findings} was developed through exploration of the test set, which is therefore exploratory for this audit. Before the development clips were analyzed, a protocol file recorded the layers, the two contrasts, the bootstrap (1,000 paired clip resamples, seed 0), the pipelines, the analysis-code hashes, and four criteria for adopting Finding (3): lower 95\% bounds above zero for both development-set contrasts; visible hand activity in at least 75\% of insertions over excluded annotation; and an active non-dominant hand in at least 75\% of simultaneous non-dominant-hand glosses. Before any rating or detector output on audit items existed, the planned check of the last two criteria by two raters on 151 video snippets was replaced by the hand-activity detector and a 20-item spot check; after the detector's calibration on training sessions, and before its application, the last criterion was redefined on the estimate corrected for the detector's sensitivity and specificity. The development clips share sessions and signers with the test set and were used earlier for system development, so the run is a prespecified within-corpus replication, not an independent validation. Both contrast criteria were met. The detector criteria were met on the measured share for insertions, and for the non-dominant hand only on the corrected estimate, whose limitations are described below; the authors decided to report Finding (3) after seeing all results.

\noindent\textbf{Hand-activity detector.}
For each hand and interval, the detector uses frames with shoulder and wrist landmarks and computes wrist height above the shoulder midline in shoulder widths (median and 90th percentile), wrist speed (mean and 90th percentile), and the share of frames in which the hand is detected; intervals with fewer than three valid frames are not assessable. A class-balanced, L2-regularized logistic regression (threshold 0.5) is fitted on annotated intervals of the 13 training sessions: positives are tokens on a hand's tier, and negatives are tokens on the other hand's tier that overlap no token on this hand's tier. Leave-one-session-out balanced accuracy is 0.84, with sensitivity 0.73 for simultaneous non-dominant-hand tokens and specificity 0.84 for the non-dominant hand. On the held-out sessions (test / development), it judges the dominant hand active during 94.6 / 92.9\% of dominant-hand gold glosses, the non-dominant hand active during 80.0 / 69.5\% of same non-dominant-hand glosses, and the non-dominant hand idle during 84.6 / 89.3\% of dominant-hand gold glosses without non-dominant-hand annotation. Either hand is active in 178 of 188 insertions over excluded annotation (94.7\%; test 49/50, development 129/138), but also in 47 of 52 insertions over unannotated time, so activity does not separate the categories. The non-dominant hand is active in 89 of 120 assessable simultaneous non-dominant-hand glosses (74.2\%; test 20/29, development 69/91). The Rogan--Gladen correction $(m+\mathrm{spec}-1)/(\mathrm{sens}+\mathrm{spec}-1)$ with the leave-one-session-out sensitivity (0.7306) and specificity (0.8427) gives 1.02 (development set alone: 1.05), which the protocol clips to 1; counting the 4 unassessable glosses as inactive gives 0.98. The correction assumes that sensitivity and specificity transfer from the training sessions to these intervals and ignores their sampling uncertainty, and the detector's training labels come from annotation presence rather than human judgments of hand activity. An estimate above 1 may itself indicate that these assumptions do not hold, so we do not interpret the corrected value as a measured activity rate.

\noindent\textbf{Spot check.}
The 151 snippets prepared for the replaced video check comprise every test-set insertion over no gold sign (61) and simultaneous non-dominant-hand gloss (30), and random samples of 30 of each from the development set. The detector disagrees with the annotation on 35 of them, and 20 were drawn at random: 13 simultaneous non-dominant-hand glosses scored inactive (11) or not assessable (2), 5 insertions over unannotated time scored active, and 2 insertions over excluded annotation scored inactive. Two co-authors independently viewed each interval $\pm 500$\,ms, marked by a red frame, and recorded whether either hand was signing and which hand(s), without knowing the item type or the detector output. Both judged the non-dominant hand active in all 11 simultaneous glosses scored inactive and in 1 of the 2 unassessable ones, and both saw hand activity in 4 of the 5 unannotated insertions and in 1 of the 2 annotated insertions scored inactive. They agreed on activity for 18 of 20 items (one rater answered yes throughout, so Cohen's $\kappa$ is uninformative) and on the hand for 15 ($\kappa=0.46$); all five disagreements concerned intervals of 250\,ms or less. Because it targets disagreements, the spot check does not estimate detector accuracy.

\noindent\textbf{Robustness and question share.}
Table~\ref{tab:hands-robust} repeats both contrasts for the three pipelines. The fine-tuned + SEA pipeline shares SEA segments with the CRL pipeline, so its coverage contrast is identical; the fine-tuned + TCN pipeline decodes its own boundaries from visual features and SEA outputs, which makes it a sensitivity check with an alternative segmenter, not an independent one. On the 25 seen-session clips, the CRL pipeline's coverage contrast is 40.8 points (32.6--50.1); its candidate contrast, 41.8 points ($-6.8$--62.4), rests on 7 simultaneous non-dominant-hand glosses. In an exploratory count, questions that overlap annotation outside the evaluation target (insertions over excluded annotation, or segments overlapping a simultaneous non-dominant-hand gloss) make up 20.5\% (95\% CI 11.8--30.0) of the 78 test questions and 21.1\% (14.8--27.3) of the 185 development questions of confidence at $k=2$, and 32.6\% (16.7--48.5) of 43 and 26.4\% (17.6--35.8) of 174 for the threshold policy. These proportions indicate exposure to out-of-target content, not verified failures of candidate-based repair.

\begin{table*}[tbp]
\caption{Coverage and candidate contrasts (percentage points, paired clip-bootstrap 95\% CI) for the three pipelines.}
\label{tab:hands-robust}
\centering\small
\begin{tabular}{@{}lrrrr@{}}
\toprule
Pipeline & Coverage, Test & Coverage, Dev. & Candidate, Test & Candidate, Dev. \\
\midrule
CRL + SEA & 36.5 [27.3, 44.7] & 34.3 [27.7, 41.0] & 28.0 [8.5, 42.8] & 30.3 [21.4, 37.2] \\
Fine-tuned + SEA & 36.5 [27.3, 44.7] & 34.3 [27.7, 41.0] & 27.8 [13.9, 40.9] & 33.8 [25.7, 40.6] \\
Fine-tuned + TCN & 37.1 [26.8, 45.1] & 45.5 [38.9, 52.5] & 35.9 [22.7, 53.1] & 35.4 [27.0, 41.8] \\
\bottomrule
\end{tabular}
\end{table*}

\noindent\textbf{Post hoc checks.}
After all protocol results were known, two re-aggregations addressed alternative explanations (Table~\ref{tab:hands-posthoc}); the unmodified definitions reproduce the protocol contrasts exactly. First, adjacent-sentence annotation in the clip padding could inflate the coverage contrast, so we counted only annotation of the clip's own sentence, and additionally restricted both time bases to the sentence interior. Second, the candidate contrast could reflect vocabulary coverage: all 30 test tokens and 83 of 94 development tokens with simultaneous non-dominant-hand glosses are in the recognizer's vocabulary. Among these in-vocabulary tokens, 16.7\% and 19.3\% are shown, versus 50.2\% and 52.2\% of in-vocabulary dominant-hand gold tokens in the corresponding sets. All variants keep lower 95\% bounds above zero.

\begin{table*}[tbp]
\caption{Post hoc variants of the coverage and candidate contrasts (percentage points, paired clip-bootstrap 95\% CI), test / development set.}
\label{tab:hands-posthoc}
\centering\small
\begin{tabular}{@{}llrr@{}}
\toprule
Pipeline & Variant & Test & Development \\
\midrule
CRL + SEA & Coverage, own-sentence annotation & 37.1 [26.4, 44.9] & 28.9 [22.0, 35.2] \\
 & Coverage, sentence interior & 30.7 [20.3, 36.3] & 34.7 [27.4, 41.9] \\
 & Candidate, in-vocabulary glosses & 33.5 [14.3, 47.9] & 32.9 [23.0, 40.3] \\
\midrule
Fine-tuned + TCN & Coverage, own-sentence annotation & 38.3 [27.7, 46.6] & 46.3 [39.3, 53.3] \\
 & Coverage, sentence interior & 35.6 [23.6, 41.7] & 45.4 [38.5, 52.7] \\
 & Candidate, in-vocabulary glosses & 42.5 [29.3, 59.6] & 38.6 [29.2, 45.6] \\
\bottomrule
\end{tabular}
\end{table*}

\section{Qualitative Cases and Further Discussion}
\label{app:discussion}
\label{app:qualitative}
\subsection{A Correctable Wrong-Gloss Example}
The working CRL interface shown in Figure~\ref{fig:crl} replays a selected segment with the predicted gloss \emph{STRANGE}. On the illustrated example, the correct alternative \emph{AGAIN} appears as a displayed candidate; the user can reject the first prediction and choose the second. This demonstrates the \emph{mechanics} of localized candidate correction. It should not be interpreted as evidence of an actual user study, nor as evidence that the remaining segments of the clip are correct: the example retains other unasked predictions, and the final generated sentence may still reflect those errors.

\subsection{Failure Modes Not Resolved by Label Substitution}
The operational taxonomy in Table~\ref{tab:repair} highlights three distinct difficulties that label replacement cannot eliminate. A missed sign with no overlapping prediction offers no selectable segment; a fragmentary insertion may require merging or deletion; and an apparent insertion overlapping annotation outside the evaluation target requires further interpretation before deciding whether to delete, relabel, or ignore it. For all three, a higher uncertainty score alone does not create the necessary edit operation. These cases motivate future experiments that combine user-initiated video review with a richer range of structural actions.

\subsection{Interpretive Limits of the Hand-Specific Audit}
Two co-authors' manual assessment of a small number of overlap-based categories was not a linguistic expert annotation study. One judged all 12 sampled cases consistent with the viewed video, while the other judged nine consistent, could not decide two merged-miss cases, and disputed one insertion with no target overlap because signing appeared to continue. The two scrutinized no-target-overlap insertions coincided with non-lexical corpus labels including a beckoning gesture and Korean fingerspelling. These observations motivate broader verification with qualified KSL annotators; they do not establish the semantic correctness of CRL's prediction on those intervals.

\subsection{From Potential Opportunities to Signer-Validated Repair}
A future user study should compare automatic recognition alone, review using a fixed list of top-five candidates, and review that permits user-initiated selection and structural editing. Measurable outcomes would include error correction rate, gloss and sentence-level fidelity, time spent reviewing per clip, perceived effort, and the user's control over the intended message. Because signed-language gloss conventions differ from natural-language writing, the study must evaluate whether gloss-based controls are usable and preferred by the intended Deaf participants rather than presupposing that they are. These are future study designs, not findings of the present work.

\end{document}